\documentclass[aps,prl,reprint,10pt,superscriptaddress,amsmath,amssymb,floatfix]{revtex4-2}

\usepackage{graphicx}
\usepackage{bm}
\usepackage{xcolor}
\usepackage[colorlinks=true,citecolor=blue,linkcolor=blue,urlcolor=blue]{hyperref}

\newcommand{\mos}{MoS$_2$}
\newcommand{\ws}{WS$_2$}

\newcommand{\Ep}{E$^\prime$}
\newcommand{\Epp}{E$^{\prime\prime}$}

\begin{document}

\title{Tunable Giant Phonon Magnetic Moments from Multiband Electron--Phonon Coupling}

\author{Tingting Wang}
\affiliation{Ministry of Education Key Laboratory of NSLSCS, Phonon Engineering Research Center of Jiangsu Province, Center for Quantum Transport and Thermal Energy Science, Institute of Physics Frontiers and Interdisciplinary Sciences, School of Physics and Technology, Nanjing Normal University, Nanjing 210023, China}
\affiliation{Department of Physics, National University of Singapore, Singapore 117542, Singapore}

\author{Shu Zhang}
\email{shu.zhang@oist.jp}
\affiliation{Collective Dynamics and Quantum Transport Unit, Okinawa Institute of Science and Technology Graduate University, Onna-son, Okinawa 904-0412, Japan}

\author{Jiangbin Gong}
\email{phygj@nus.edu.sg}
\affiliation{Department of Physics, National University of Singapore, Singapore 117542, Singapore}

\author{Lifa Zhang}
\email{phyzlf@njnu.edu.cn}
\affiliation{Ministry of Education Key Laboratory of NSLSCS, Phonon Engineering Research Center of Jiangsu Province, Center for Quantum Transport and Thermal Energy Science, Institute of Physics Frontiers and Interdisciplinary Sciences, School of Physics and Technology, Nanjing Normal University, Nanjing 210023, China}

\date[]{}

\begin{abstract}
Chiral phonons can drive spin currents through angular momentum transfer and, as recent experiments show, carry effective magnetic moments comparable to an electron's.
Predicting these moments requires identifying which of the many electronic transitions dominate.
We find that, beyond the known mirror symmetry selection rule, occupation differences select the contributing transitions, while coupling and detuning set their splitting efficiency.
Our first-principles multiband calculations show that an occupied, off-resonant band-edge transition dominates the \Epp{} moment in monolayer \mos{}.
A more strongly coupled transition near resonance remains inactive because both bands are empty.
Large detunings weaken the symmetry-allowed \Ep{} response, explaining its experimentally unresolved splitting.
Time-reversal breaking permits \Epp{} splitting with horizontal mirror symmetry intact, while weak mirror breaking enables the observed cross-circular Raman readout at normal incidence.
In \ws{}, strong coupling and near resonance coincide at the occupied band edge.
We predict a valley-center splitting per valley-polarized electron about 36 times that in \mos{}.
Gates and light switch the band-edge contribution on and off.
In \ws{}, gating more than doubles the splitting efficiency before resonant absorption sets in.
Our multiband criterion shows how to design giant phonon magnetic moments through band engineering and tune them by controlling carrier occupations.
\end{abstract}

\maketitle

\textit{Introduction.}---%
Chiral phonons carry angular or pseudo-angular momentum~\cite{Wang2024ChiralReview,Sun2026ChiralPhononics} and participate in valley scattering and Hall-type heat transport~\cite{ZhangNiu2015Chiral,Zhu2018Chiral,Strohm2005PhononHall}.
Crystal symmetry constrains their circular polarization and coupling to light and electrons~\cite{yang2026symmetry,ZhangNiu2015Chiral,Zhu2018Chiral,wang-2022-c4,Saparov2022MolecularBerry,Baydin2022SoftChiral,MolinaSanchezWirtz2011Phonons,Scheuschner2015InterlayerRaman,Chakraborty2012Symmetry,SongDery2013,Gilardoni2021}.
Phonon angular momentum contributes to the Einstein--de Haas effect~\cite{ZhangNiu2014Angular}.
Under a temperature gradient, it can generate spin currents in nonmagnetic materials~\cite{Kim2023ChiralSpinSeebeck} and even exert a measurable torque on a macroscopic crystal~\cite{Zhang2025MeasurementPAM}.
Equally striking is the magnetic response of the lattice vibrations themselves.
Magneto-optical and terahertz experiments reveal effective phonon magnetic moments comparable to that of an electron~\cite{Cheng2020LargeMoment,Hernandez2023GiantMoment,Tang2024ExcitonActivated}, orders of magnitude above ionic estimates~\cite{Juraschek2017Dynamical,JuraschekSpaldin2019Orbital}.
These large responses point to electronic dressing of the lattice through phonon-induced orbital magnetization~\cite{Ren2021TopologicalMagnetization,Zhang2023GateTunable} or coupling to magnetic electronic excitations~\cite{Chaudhary2024OrbitLattice,Lujan2024SpinOrbitExciton}. First-principles electron--phonon theory now quantifies this electronic contribution in various materials~\cite{Wang2025EPCPhononMoment,Chen2026Nonadiabatic}. In a multiband spin--orbit-coupled system, a phonon can couple to many electronic transitions with different energies, coupling strengths, and occupation differences. The most strongly coupled or nearly resonant transitions may connect empty bands and remain inactive, leaving occupied, detuned transitions to carry the response. The central question is which of these transitions dominate the phonon magnetic response and how their contributions can be controlled.

Semiconducting transition-metal dichalcogenide monolayers provide a natural setting for addressing this question.
Spin--orbit coupling splits their conduction bands by a few to several tens of meV~\cite{Xiao2012SpinValley,Liu2013ThreeBand,Kosmider2013ConductionSOC}, placing interband transitions on the phonon energy scale.
Horizontal mirror symmetry restricts the spinful transitions a phonon can couple to, with mirror-even \Ep{} and mirror-odd \Epp{} phonons selecting complementary transitions~\cite{MolinaSanchezWirtz2011Phonons}.
In \mos{}, a magnetic field splits the \Epp{} doublet with an effective moment of about $2.5\,\mu_B$, while no splitting is resolved for the \Ep{} doublet~\cite{Tang2024ExcitonActivated}.
Near the A-exciton resonance, the split \Epp{} doublet also appears in normal-incidence Raman backscattering~\cite{Tang2024ExcitonActivated}, although horizontal mirror symmetry forbids this readout in an ideal monolayer~\cite{MolinaSanchezWirtz2011Phonons}.
Explaining these observations requires distinguishing what produces the mode-dependent splitting, what enables Raman readout, and what enhances its intensity.
Few-level models~\cite{Thalmeier1977,Chaudhary2024OrbitLattice} leave open whether the band-edge transition invoked to explain \Epp{} splitting in \mos{}~\cite{Mustafa2025MoS2} dominates the full multiband response.

In this Letter, we establish a multiband criterion for designing giant, tunable phonon magnetic moments.
We combine the known symmetry selection rules, the full frequency-dependent phonon response, and first-principles couplings across the multiband spectra of \mos{} and \ws{}.
In \mos{}, we compare the occupied band-edge transition with a more strongly coupled, near-resonant transition between empty bands.
We contrast the \Epp{} and \Ep{} responses and distinguish magnetic splitting from Raman readout and its resonant enhancement.
In \ws{}, we examine how stronger coupling, smaller detuning, and gating enhance the near-resonant band-edge response.
We predict substantially stronger, gate-tunable splitting per unit valley imbalance in \ws{} and zero-field splitting under valley-selective pumping, enabling electrical and optical control of chiral-phonon energies.

\begin{figure}[t]
\includegraphics[width=\linewidth]{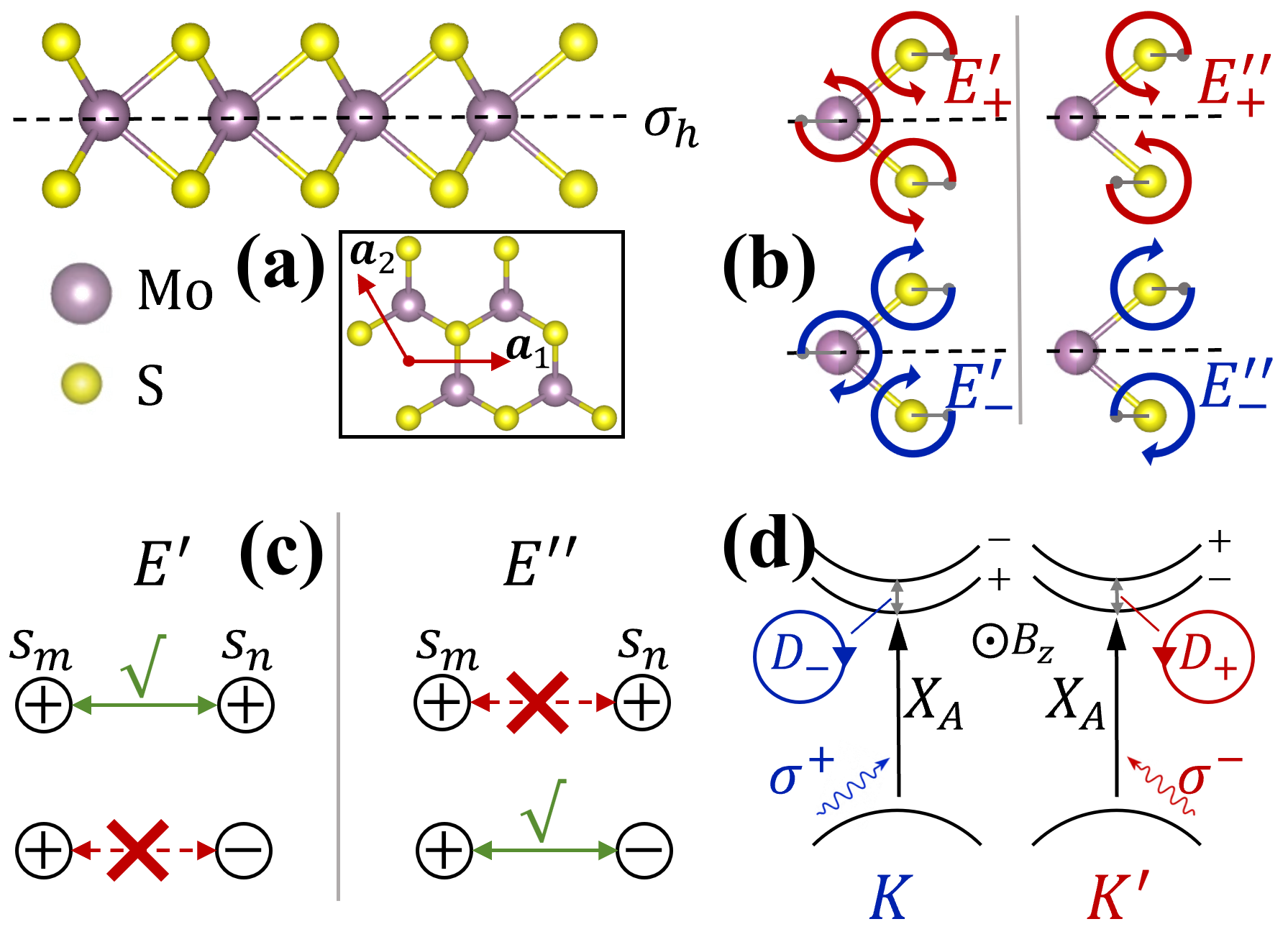}
\setlength{\abovecaptionskip}{-10 pt plus 2pt minus 2pt}
\setlength{\belowcaptionskip}{-5pt plus 2pt minus 2pt}
\caption{\label{fig:concept}
Mirror and valley selection of electronic channels in monolayer \mos{}. (a) Side and top views with the mirror plane $\sigma_h$ and lattice vectors ${\bf a}_{1,2}$. (b) Circular modes $D_\pm$ of the mirror-even \Ep{} and mirror-odd \Epp{} doublets, labeled $E'_\pm$ and $E''_\pm$, respectively. The \Ep{} modes displace the two S layers identically in plane, whereas the \Epp{} modes displace them oppositely with Mo at rest. (c) Mirror symmetry selection rule for electron--phonon coupling between states with mirror labels $s_m,s_n=\pm1$. Crosses mark symmetry-forbidden electron--phonon matrix elements. (d) Valley-selective optical excitation and \Epp{} coupling. Black arrows mark $\sigma^+$ ($\sigma^-$) creation of A excitons $X_A$ at $K$ ($K'$). Gray double arrows mark the $D_-$ ($D_+$) coupling between the spin--orbit-split conduction branches, which carry opposite mirror labels ($\pm$). $B_z$ denotes the out-of-plane magnetic field.}
\end{figure}

\textit{Symmetry hierarchy of electronic dressing.}---%
In a multiband crystal, electron--phonon coupling dresses a zone-center phonon through interband electronic transitions.
The phonon displacement pattern repeats in every unit cell, so its induced potential couples electronic states only at the same crystal momentum.
The coupling matrix element is
\begin{equation}
g_{mn}^{\lambda}({\bf k})=Q_{\lambda,\mathrm{zpf}}
\left\langle\psi_{m{\bf k}}\left|
\frac{\partial H_{\rm el}}{\partial Q_\lambda}
\right|\psi_{n{\bf k}}\right\rangle,
\label{eq:g_main}
\end{equation}
where $|\psi_{n{\bf k}}\rangle$ is a Bloch spinor, with $m,n$ labeling electronic bands and ${\bf k}$ the crystal momentum.
Here $H_{\rm el}$ is the spin--orbit-coupled electronic Hamiltonian, and $Q_\lambda$ is the normal coordinate of phonon mode $\lambda$ with zero-point amplitude $Q_{\lambda,\mathrm{zpf}}$.
The factor $Q_{\lambda,\mathrm{zpf}}$ gives $g_{mn}^{\lambda}({\bf k})$ units of energy, allowing direct comparison with electronic transition energies and detunings (Sec.~S1 of the Supplemental Material~\cite{SupplementalMaterial}).
In semiconducting transition-metal dichalcogenide monolayers such as \mos{} and \ws{}, these transitions are constrained by horizontal mirror symmetry, threefold rotation, and time reversal.
Reflection through the horizontal mirror plane $\sigma_h$ in Fig.~\ref{fig:concept}(a) exchanges the two chalcogen layers.
At every in-plane momentum, Bloch states carry mirror labels $s_n=\pm1$, defined by $M_z|\psi_n\rangle=is_n|\psi_n\rangle$.
The spinful mirror operator $M_z$ acts on both orbital and spin degrees of freedom, so these labels remain well defined for spin-mixed states.
Phonon modes likewise have a definite mirror parity $\chi_\lambda$.
Under $\sigma_h$, the \Ep{} displacement pattern in Fig.~\ref{fig:concept}(b) is unchanged, whereas the \Epp{} pattern reverses sign, giving $\chi_\lambda=+1$ and $-1$, respectively.
The phonon-induced potential carries the same mirror parity $\chi_\lambda$, so the coupling obeys
\begin{equation}
g_{mn}^{\lambda}=\chi_\lambda s_ms_n g_{mn}^{\lambda},
\qquad
g_{mn}^{\lambda}\ne0\ \Longrightarrow\ s_ms_n=\chi_\lambda .
\label{eq:nonzero_main}
\end{equation}
Figure~\ref{fig:concept}(c) summarizes this mirror symmetry selection rule, which is well established in theories of carrier scattering, transport, and phonon damping~\cite{SongDery2013,Gilardoni2021,GordonKee2018SelectiveDamping,Alidoosti2022MirrorEPC}.
At each momentum, the rule identifies the mirror-allowed band pairs for a given phonon, or its electronic channels, independently of their transition energies and occupations.

At the valley centers $K$ and $K'$, threefold rotation $C_3$ restricts each mirror-allowed transition to at most one circular component of a phonon doublet.
For either the \Ep{} or \Epp{} doublet, the circular components $D_\pm=(D_x\pm iD_y)/\sqrt{2}$ combine two orthonormal real displacement patterns $D_x$ and $D_y$ with the same mirror parity $\chi_\lambda$.
Because $D_+$ and $D_-$ carry opposite pseudo-angular momenta, $C_3$ permits coupling only to a component matching the pseudo-angular momentum difference between the two electronic states, modulo three~\cite{ZhangNiu2015Chiral}.
Time reversal maps $K$ onto $K'$ and $D_\pm$ onto $D_\mp$, so time-reversed partner transitions couple to opposite circular components.

\textit{Tunable magnetic responses.}---%
Beyond these symmetry constraints, the coupling strength, detuning, and occupation difference determine the contribution of each allowed transition to phonon dressing.
When an allowed electronic transition is nearly resonant with the phonon, the electronic excitation and phonon mix into hybrid modes~\cite{Thalmeier1977,Chaudhary2024OrbitLattice,Mustafa2025MoS2}.
A far-detuned transition instead shifts the phonon energy through level repulsion.
Both effects require a nonzero occupation difference between the initial and final electronic states.
Gating, optical pumping, or magnetic fields can activate or suppress a channel by changing these occupations.
The phonon Dyson equation~\cite{Thalmeier1977,Chaudhary2024OrbitLattice} provides a unified description of both regimes.
The poles of the phonon propagator give the coupled phonon--electronic mode energies $E_{\alpha j}$, with $\alpha=\pm$ labeling circular components and $j=1,2,\ldots$ labeling branches:
\begin{equation}
\begin{aligned}
\frac{E_{\alpha j}^{2}-E_{\rm ph}^{2}}{2E_{\rm ph}}
&=\Pi_\alpha(E_{\alpha j},B),\\
\Pi_\alpha(E,B)&=\sum_r |g_r|^2\,\mathcal R_{\alpha r}(E,B).
\end{aligned}
\label{eq:selfenergy_main}
\end{equation}
Here, $E_{\rm ph}$ is the bare phonon energy.
An out-of-plane magnetic field $B=B_z$ breaks time-reversal symmetry, allowing the circular components to acquire different self-energies $\Pi_\alpha$ and split.
The $C_3$ symmetry ensures that the phonon self-energy is diagonal in $\alpha$.
The sum in $\Pi_\alpha$ runs over the symmetry-allowed transition channels $r$ across the entire electronic spectrum.
For channel $r$, $g_r$ is the matrix element in Eq.~(\ref{eq:g_main}) for the symmetry-selected circular component.
The response function $\mathcal R_{\alpha r}$ depends on the transition energy $\Delta_r$, detuning $\delta_r=\Delta_r-E_{\rm ph}$, occupation differences, and broadening (Appendix~A).
Relevant transitions can lie near or below the phonon energy, where adiabatic theories of phonon magnetic moments~\cite{Ren2021TopologicalMagnetization,Zhang2023GateTunable} break down~\cite{Chen2026Nonadiabatic}.
We therefore retain the full frequency dependence of $\Pi_\alpha$~\cite{Thalmeier1977}, which captures both resonant mixing and off-resonant shifts.

Circularly polarized excitation provides valley-selective control of the occupation differences between electronic states.
As illustrated in Fig.~\ref{fig:concept}(d), $\sigma^+$ ($\sigma^-$) light creates A excitons at $K$ ($K'$)~\cite{Cao2012ValleyDichroism}.
These mirror-even dipole transitions place the electron in the conduction branch sharing the mirror label of the valence-band top.
This excitation creates an occupation difference between the two spin--orbit-split branches at the conduction-band edge~\cite{Xiao2012SpinValley,Kosmider2013ConductionSOC}.
The branches share the same orbital character but carry opposite spins, and hence opposite mirror labels~\cite{SongDery2013,Gilardoni2021}.
Transitions between these branches thus couple only to the mirror-odd \Epp{} doublet.
In \mos{} and \ws{}, such transitions lie below the \Epp{} phonon energy, and circular phonon components are dressed through virtual absorption and emission in the response function.
Within each valley, these processes shift the two circular components in opposite directions.
In \mos{}, with the lower branch more populated, transitions at $K$ shift $D_-$ upward and $D_+$ downward, while those at $K'$ do the opposite.
The reversed conduction-band spin ordering in \ws{} swaps the circular assignments of these effects, leaving the time-reversal structure intact.
In both cases, the \Epp{} doublet is split by the imbalance between the lower-minus-upper occupation differences $w_{rK}$ and $w_{rK'}$, tunable by circularly polarized pumping:
\begin{equation}
\begin{aligned} E_+(B)-E_-(B)&\simeq\sum_r\Lambda_r\left[w_{rK'}(B)-w_{rK}(B)\right],\\
\Lambda_r&=\frac{2E_{\rm ph}|g_r|^2}{E_{\rm ph}^2-\Delta_r^2},\end{aligned}
\label{eq:split_main}
\end{equation}
where $E_\pm(B)$ are the energies of the phonon-dominated modes and $\Lambda_r$ is the splitting efficiency of channel $r$ defined per unit valley imbalance.
This efficiency scales quadratically with the coupling strength and increases sharply as the transition approaches resonance.
Equation~(\ref{eq:split_main}) holds away from resonance, with the transition energies fixed at their zero-field values.
Its occupation-difference bracket follows the \mos{} assignment, with $K$ and $K'$ interchanged for \ws{} (Appendix~A).
For thermalized carriers, the magnetic field $B$ also tunes $w_{rK}(B)$ and $w_{rK'}(B)$.
It preserves the mirror symmetry selection rule but shifts the energy levels of the two valleys oppositely, redistributing carriers between them (Appendix~B).
The doublet splitting gives the effective phonon magnetic moment $\mu_{\rm eff}=-(1/2)d(E_+-E_-)/dB|_{B=0}$.
Field-dependent populations of low-lying electronic levels likewise split degenerate phonons in rare-earth halides and magnetic insulators~\cite{Schaack1977,Thalmeier1977,Lujan2024SpinOrbitExciton}.

\begin{figure}[t]
\includegraphics[width=\linewidth]{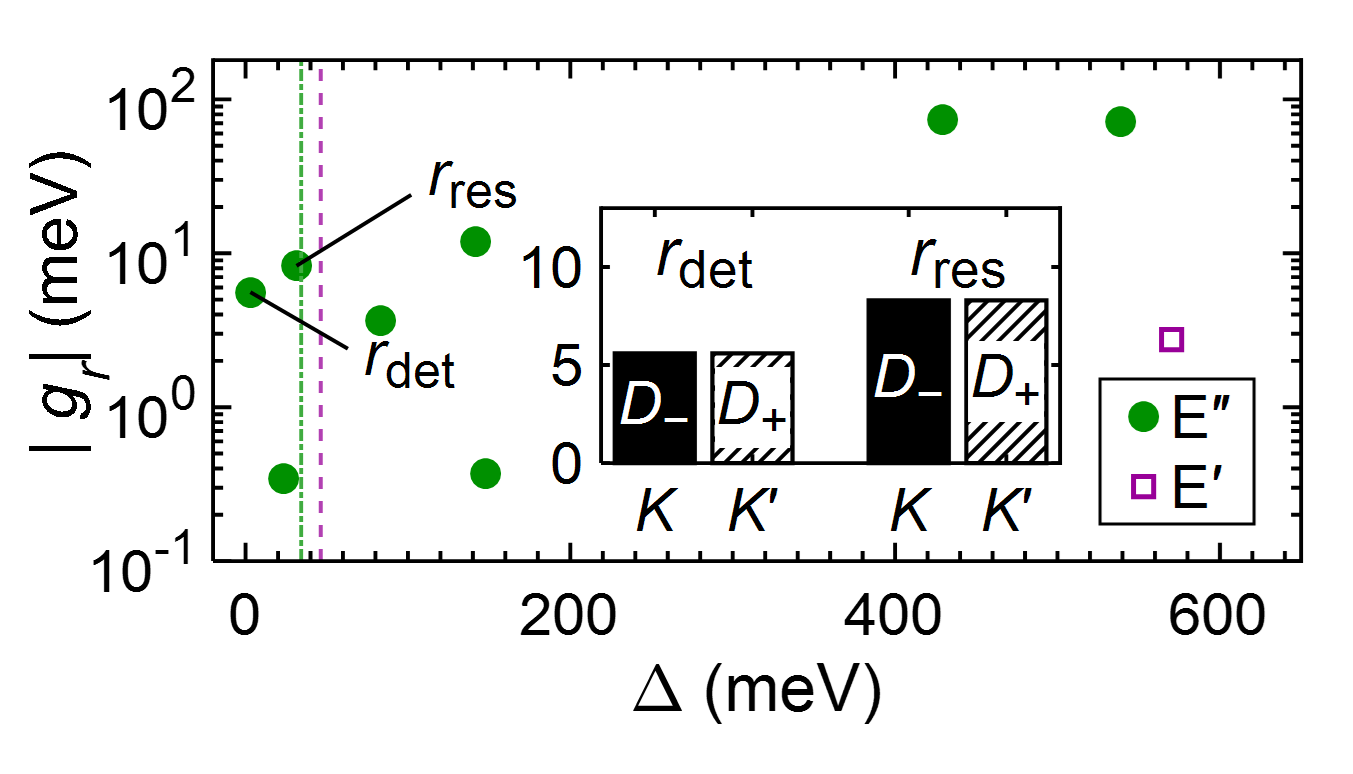}
\setlength{\abovecaptionskip}{-15 pt plus 2pt minus 2pt}
\setlength{\belowcaptionskip}{-12pt plus 2pt minus 2pt}
\caption{\label{fig:local}
Multiband electronic channels in monolayer \mos{} at zero field. Coupling magnitude $|g_r|$ to the symmetry-selected circular component versus transition energy $\Delta\le600\,{\rm meV}$ at $K$ for mirror-allowed pairs among bands 23--34. Green dash-dotted and purple dashed lines mark the \Epp{} and \Ep{} phonon energies, respectively. The detuned band-edge pair $r_{\rm det}$ (27--28) and the near-resonant pair $r_{\rm res}$ (29--30) are labeled. Inset: \Epp{} coupling magnitudes of $r_{\rm det}$ and $r_{\rm res}$ at $K$ and $K'$ on a linear scale. Hatched (solid) bars denote $D_+$ ($D_-$). Large \Ep{} detunings account for the unresolved \Ep{} splitting observed in Ref.~\cite{Tang2024ExcitonActivated}.}
\end{figure}

\textit{Multiband analysis of \mos{}.}---%
In \mos{}, the band-edge conduction pair is far detuned from the \Epp{} phonon, whereas a more strongly coupled, near-resonant pair has its lower band $1.38\,{\rm eV}$ above the conduction-band edge.
Figure~\ref{fig:local} plots coupling magnitudes against transition energies up to $600\,{\rm meV}$ at $K$ for mirror-allowed channels among bands 23--34.
The bands are numbered by increasing energy, and the couplings are calculated using density-functional perturbation theory with spin--orbit coupling~\cite{Giannozzi2009QE,Giannozzi2017QE} (Sec.~S2 of the Supplemental Material~\cite{SupplementalMaterial}).
The calculated \Epp{} and \Ep{} phonon energies, $34.26$ and $46.31\,{\rm meV}$, agree closely with the measured values of $33.5$ and $47.6\,{\rm meV}$, respectively~\cite{Tang2024ExcitonActivated}.

All four transitions below $100\,{\rm meV}$ connect spin--orbit-split partners with opposite mirror labels and are thus allowed only for \Epp{}.
The band-edge pair 27--28, $r_{\rm det}$, has a transition energy of only $2.98\,{\rm meV}$~\cite{Kosmider2013ConductionSOC,Kormanyos2015kp}, far below the \Epp{} phonon energy.
Pair 29--30, $r_{\rm res}$, lies within $2.90\,{\rm meV}$ of the \Epp{} phonon energy.
Its coupling magnitude $|g_r|$ to the selected circular component is also larger, $8.29\,{\rm meV}$ versus $5.59\,{\rm meV}$ for $r_{\rm det}$.
For both channels, $C_3$ symmetry selects $D_-$ at $K$ and $D_+$ at $K'$, as shown in the inset of Fig.~\ref{fig:local}.
Beyond the $600\,{\rm meV}$ range of Fig.~\ref{fig:local}, the \Ep{} couplings for valence--conduction pairs 26--27 and 25--28 exceed the \Epp{} coupling for $r_{\rm det}$ (Sec.~S3).
Yet large detunings make the symmetry-allowed \Ep{} magnetic response two orders of magnitude weaker than that of \Epp{}.
This explains why the experiment resolves the \Epp{} splitting but not the \Ep{} splitting~\cite{Tang2024ExcitonActivated}.

\begin{figure}[t]
\includegraphics[width=\linewidth]{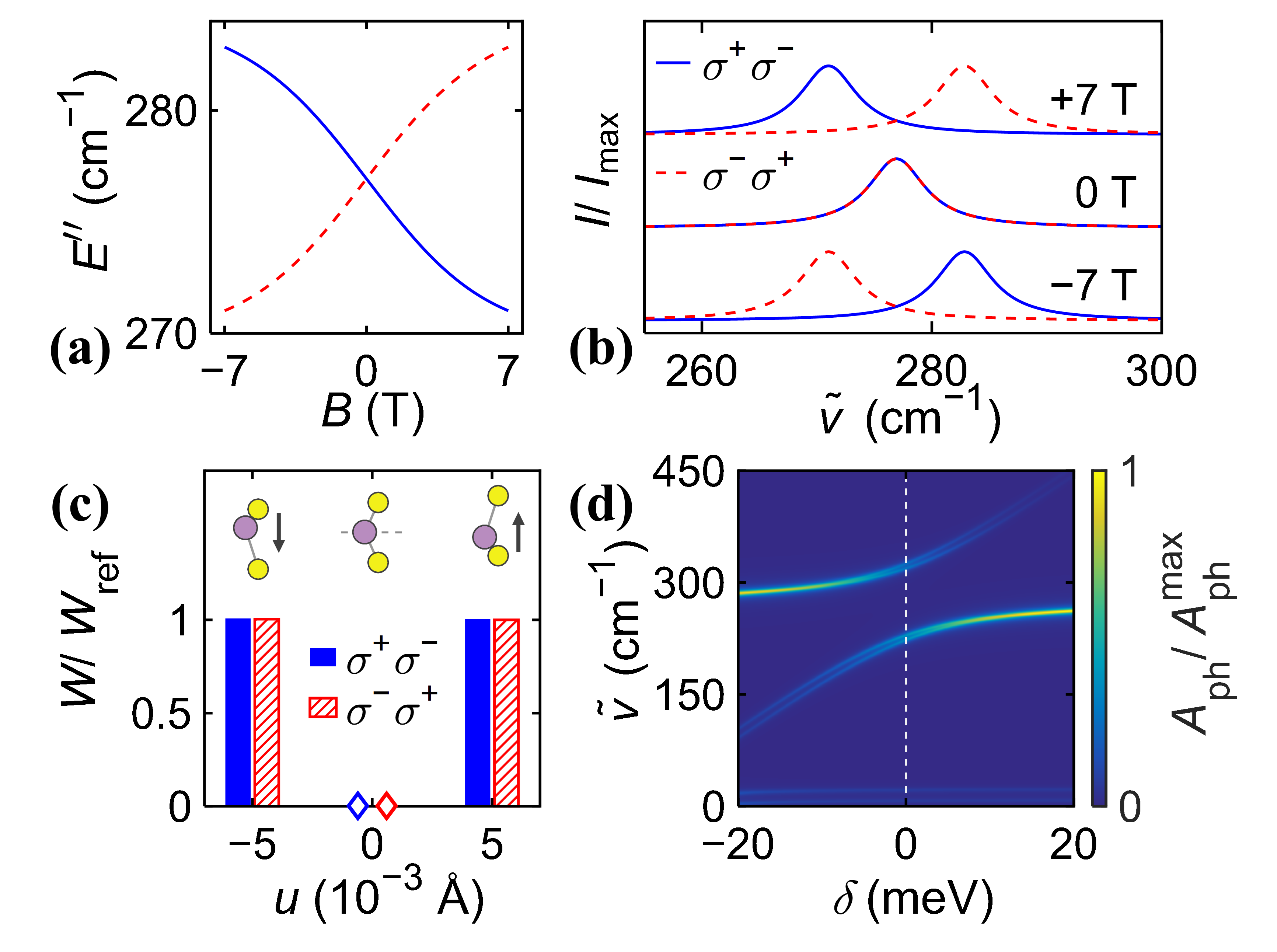}
\setlength{\abovecaptionskip}{-10 pt plus 2pt minus 2pt}
\setlength{\belowcaptionskip}{-10pt plus 2pt minus 2pt}
\caption{\label{fig:bse}
Population-driven splitting and optical readout of the \Epp{} doublet in \mos{}. (a) Field-dependent phonon wavenumbers at $12\,{\rm K}$ for a thermalized band-edge ensemble with one electron per unit cell. (b) Corresponding Raman spectra at $B=+7$, $0$, and $-7\,{\rm T}$. In (a,b), blue solid and red dashed lines denote $D_-$ and $D_+$, read through the $\sigma^+\sigma^-$ and $\sigma^-\sigma^+$ configurations, respectively. Circular polarizations are defined about the fixed $z$ axis, with the incident polarization listed first. Each spectrum is normalized to its maximum $I_{\rm max}$ and offset vertically. (c) Cross-circular readout weights $W$ for mirror-odd S-layer displacements $u=-0.005$, $0$, and $+0.005\,\text{\AA}$ along $z$. Weights are normalized to the $\sigma^+\sigma^-$ value $W_{\rm ref}$ for the positive-displacement structure used in (b). Inset arrows indicate the sign of $u$, and diamonds show vanishing weights at $u=0$. Panels (a)--(c) explain the observed cross-circular selectivity and field-reversed peak ordering~\cite{Tang2024ExcitonActivated,Mustafa2025MoS2}. (d) Phonon spectral density $A_{\rm ph}$ versus detuning $\delta$ of $r_{\rm res}$ at $7\,{\rm T}$ in a truncated two-channel model with fixed occupation differences. The color scale is normalized to the maximum $A_{\rm ph}^{\rm max}$ over the map, and the dashed line marks resonance, $\delta=0$. Throughout, $\widetilde\nu=E/(hc)$ denotes the wavenumber.}
\end{figure}

\textit{Phonon magnetism and optical readout in \mos{}.}---%
At $12\,{\rm K}$, thermalized electrons occupy the band-edge pair $r_{\rm det}$, while both bands of the higher-lying $r_{\rm res}$ remain empty.
A magnetic field or optical valley pumping~\cite{Mak2012ValleyPolarization,Zeng2012ValleyPolarization} can create a valley imbalance in the $r_{\rm det}$ channel and split the \Epp{} doublet via Eq.~(\ref{eq:split_main}).
We calculate the field-driven response in Fig.~\ref{fig:bse}(a) for a thermalized band-edge ensemble with one electron per unit cell.
For $B>0$, electrons preferentially occupy the lower-energy valley $K'$, shifting $D_+$ above $D_-$.
The zero-field slope of the splitting gives $|\mu_{\rm eff}|=2.54\,\mu_B$.
This value is close in magnitude to the approximately $2.5\,\mu_B$ inferred from finite-field Raman measurements~\cite{Tang2024ExcitonActivated,Mustafa2025MoS2}.
Valley population redistribution accounts for $99.6\%$ of this moment, while the field-induced shifts of the transition energies contribute only $0.4\%$.
Both branches remain predominantly phonon-like.
The calculated lower-state valley polarization follows a hyperbolic tangent in $B/T$ (Appendix~B).
This thermal factor is also used to describe the measured temperature dependence of the splitting at fixed field~\cite{Mustafa2025MoS2}.
The same electronic response also produces a weak quadratic low-field shift of the mean phonon energy through field-dependent occupations and transition energies (Sec.~S3).

In normal-incidence Raman backscattering, both dipole operators are mirror even, so $\sigma_h$ forbids readout of the mirror-odd \Epp{} doublet even at resonance~\cite{MolinaSanchezWirtz2011Phonons}.
A weak perturbation that breaks $\sigma_h$ while preserving threefold rotation $C_3$, such as a substrate or an out-of-plane gating field, opens the Raman readout.
The cross-circular readout weights calculated with the Bethe--Salpeter approach~\cite{Onida2002BSE,Marini2009Yambo,Sangalli2019Yambo} vanish in the symmetric monolayer and become finite under mirror-odd displacements, as shown in Fig.~\ref{fig:bse}(c).
In the calculated spectra, the \Epp{} doublet appears only in cross-circular configurations, which also carry the Raman-allowed \Ep{} mode~\cite{Chen2015HelicityRaman}.
With $C_3$ preserved, each configuration resolves one circular branch.
For the thermalized ensemble, the Raman peaks in Fig.~\ref{fig:bse}(b) coincide at zero field and split by $11.8\,{\rm cm}^{-1}$ at $7\,{\rm T}$.
Reversing the field exchanges the peak positions between the two cross-circular configurations.
The observed cross-circular selectivity and field-reversed peak ordering are thus explained without adjustable parameters~\cite{Tang2024ExcitonActivated,Mustafa2025MoS2}.
Field-induced valley redistribution at the band edge accounts for most of the \Epp{} splitting, weak mirror breaking enables Raman readout, and the A-exciton resonance enhances its intensity.

If an occupation difference were established between the two bands of $r_{\rm res}$, the electronic excitation would hybridize with the \Epp{} phonon.
Figure~\ref{fig:bse}(d) illustrates this hybridization in a truncated two-channel model with fixed occupation differences (Appendix~B).
As the detuning of $r_{\rm res}$ is varied through zero, the hybrid branches exhibit an avoided crossing and exchange their phonon spectral weight.

\begin{figure}[t]
\includegraphics[width=\linewidth]{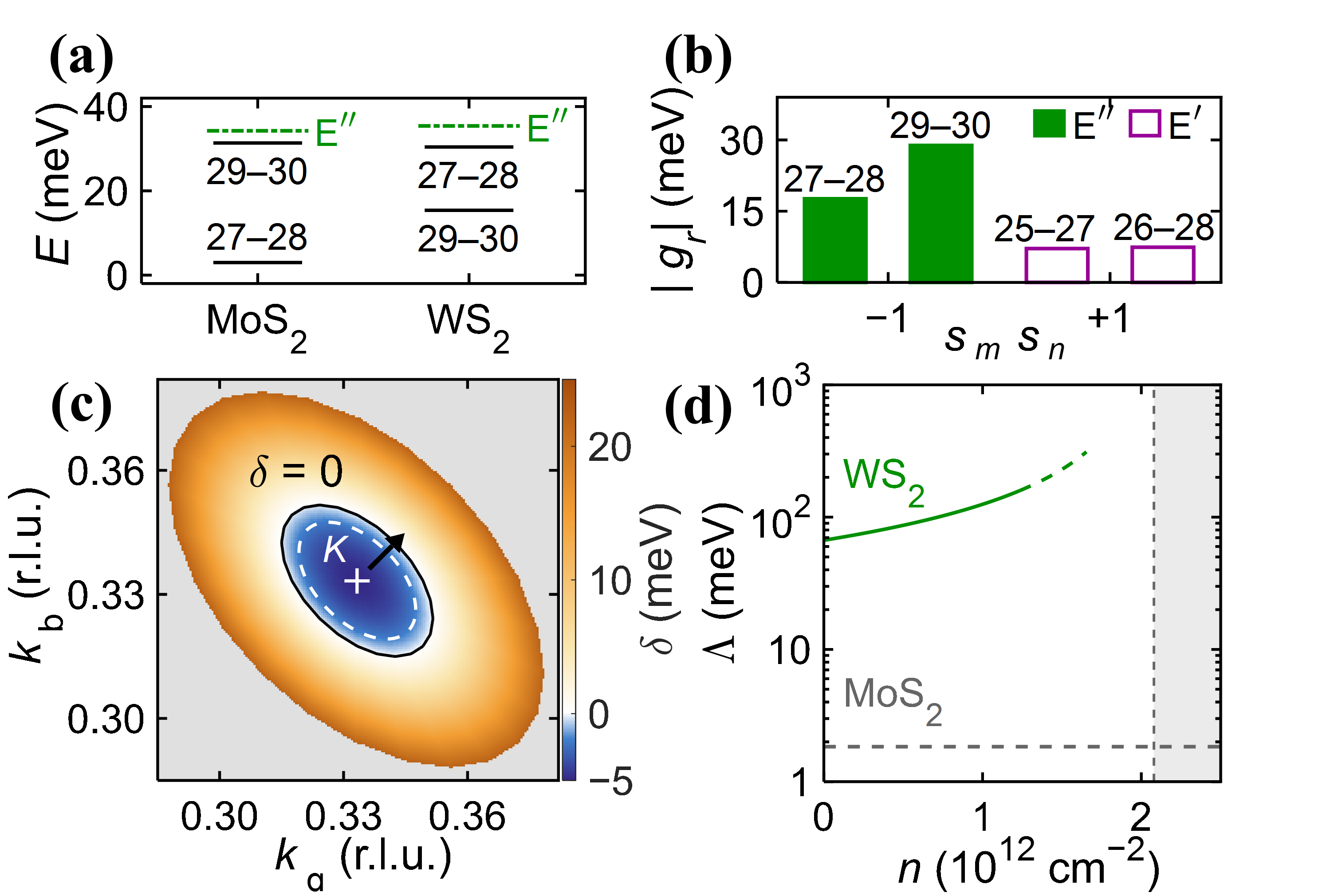}
\setlength{\abovecaptionskip}{-10 pt plus 2pt minus 2pt}
\setlength{\belowcaptionskip}{-5pt plus 2pt minus 2pt}
\caption{\label{fig:ws2}
Resonant control of phonon magnetism in \ws{}. (a) Transition energies of the two lowest conduction-band pairs at $K$ and \Epp{} phonon energies in \mos{} and \ws{}. (b) Coupling magnitudes $|g_r|$ for the labeled pairs in \ws{} at $K$, grouped by $s_ms_n$. (c) Detuning $\delta({\bf k})=\Delta({\bf k})-E_{\rm ph}$ of the \ws{} band-edge pair 27--28 around $K$ in reciprocal-lattice coordinates $(k_a,k_b)$. The black contour marks resonance, $\delta=0$. The white dashed Fermi contour at $n=1.23\times10^{12}\,{\rm cm}^{-2}$ corresponds to the solid-curve endpoint in (d). The arrow indicates its outward expansion with increasing electron density. Gray regions are unsampled. (d) Splitting efficiency $\Lambda$ averaged over the \ws{} Fermi contour versus total electron density $n$, with the valley-center \mos{} value for reference. The green dashed segment approaches the validity limit of the off-resonant expression (Appendix~C). The vertical line marks $\delta=0$ on the Fermi contour, with the absorption region shaded.}
\end{figure}

\textit{Resonant control of phonon magnetism in \ws{}.}---%
Replacing Mo by W brings the band-edge channel populated by doping close to resonance, as shown in Fig.~\ref{fig:ws2}(a).
The stronger spin--orbit coupling of W increases the band-edge transition energy~\cite{Kosmider2013ConductionSOC,Kormanyos2015kp}, leaving it just $5.0\,{\rm meV}$ below the \Epp{} phonon energy.
The electron--phonon coupling also increases, reaching $|g_r|=17.62\,{\rm meV}$.
Using the same first-principles approach and coupling normalization, we predict a valley-center splitting efficiency $\Lambda_r$ about 36 times that in \mos{} (Appendix~C).
Pair 29--30 has an even stronger coupling but remains empty under band-edge doping.
The \Ep{} transitions in Fig.~\ref{fig:ws2}(b) are far detuned, yielding a magnetic response orders of magnitude weaker than that of \Epp{} (Sec.~S3).

For degenerate electrons in gate-doped \ws{}, the field-induced valley imbalance develops near the Fermi contour.
Increasing the electron density expands the Fermi contour toward the zero-detuning ring in Fig.~\ref{fig:ws2}(c).
The splitting efficiency on this contour more than doubles from its valley-center value before resonance, as shown in Fig.~\ref{fig:ws2}(d).
Assuming a circular Fermi contour, we estimate that it reaches this ring at a total electron density $n\simeq2\times10^{12}\,{\rm cm}^{-2}$.
Occupied band-edge states on the ring can then resonantly absorb an \Epp{} phonon.
At this density, the collective coupling to these transitions is much smaller than the width of the electronic spin-flip continuum.
The \Epp{} doublet therefore broadens without developing resolved hybrid branches (Appendix~C).
The enhanced phonon splitting, its growth with electron density, and the onset of broadening can be tested in gate-dependent cross-circular magneto-Raman measurements.

\textit{Discussion.}---%
Our first-principles multiband analysis establishes a criterion for designing giant phonon magnetic moments in semiconducting transition-metal dichalcogenide monolayers.
Beyond the known mirror symmetry selection rule, occupation determines which allowed transitions contribute, while coupling and detuning set their splitting efficiency.
In \mos{}, field-induced valley redistribution in the detuned band-edge pair dominates the \Epp{} magnetic response.
The more strongly coupled, near-resonant pair remains inactive because both bands are empty.
Some valence--conduction transitions couple more strongly to \Ep{} than the band-edge pair does to \Epp{}.
Yet their large detunings explain why the \Ep{} splitting remains experimentally unresolved.
In \ws{}, strong coupling and near resonance coincide in the occupied band-edge pair, enhancing the splitting per unit valley imbalance.
Time-reversal breaking permits the \Epp{} splitting with horizontal mirror symmetry intact, while mirror breaking enables its Raman readout in normal-incidence backscattering.

Independent measurements of the \Epp{} splitting and the band-edge valley occupation imbalance can test the calculated splitting efficiency $\Lambda$.
Once $\Lambda$ is calibrated, the splitting provides a quantitative Raman probe of this imbalance.
For degenerate electrons at fixed field, we predict that gating in \ws{} more than doubles the splitting before resonant absorption broadens the spectrum (Appendix~C).
Optical control of carrier occupations complements optical modulation of electron--phonon coupling~\cite{Yang2026UltrafastEPC} and light-induced phonon-mediated magnetization~\cite{Zhang2023LightInduced}.
A valley occupation imbalance sustained by valley-selective pumping should split the \Epp{} doublet at zero field.
Reversing this imbalance reverses the splitting, allowing valley-selective light to control chiral-phonon energies through electronic occupations.
Guided by this criterion, we identify MoSe$_2$ as a candidate for near-resonant band-edge coupling to \Epp{} based on reported electronic and vibrational energies~\cite{Kormanyos2015kp,Nam2015MoSe2Raman}.
In WSe$_2$, the band-edge transition lies above the \Epp{} phonon energy~\cite{Kormanyos2015kp,Liu2019ChiralPhononReplicas}, implying a negative splitting efficiency $\Lambda$.

\begin{acknowledgments}
This work was supported by the National Key Research and Development Program of China (No. 2023YFA1407001) and the Department of Science and Technology of Jiangsu Province (No. BK20220032). T.W. acknowledges support by the China Scholarship Council.
\end{acknowledgments}

\textit{Data availability.}---The data that support the findings of this article are available from the authors upon reasonable request.

\bibliographystyle{apsrev4-2}
\bibliography{references}
\nocite{SongDery2013,Gilardoni2021,Perdew1996PBE,Hamann2013ONCV,Giannozzi2009QE,Giannozzi2017QE,NalabothulaLetzElPhC,Mustafa2025MoS2,RohlfingLouie2000BSE,Onida2002BSE,Marini2009Yambo,Sangalli2019Yambo,Mak2010DirectGap}

\clearpage
\section*{End Matter}
\vspace{-\baselineskip}
\setcounter{equation}{0}
\renewcommand{\theequation}{A\arabic{equation}}
\renewcommand{\theHequation}{A\arabic{equation}}

\textit{Appendix A: From the phonon response to the splitting efficiency.}---For a fixed circular component, a pair $r$ contributes through two virtual processes, one in each valley. For occupation differences $w_{rK}$ and $w_{rK'}$, the response in Eq.~(\ref{eq:selfenergy_main}) is
\begin{equation}
\mathcal R_{-r}(E,B)=\frac{w_{rK}(B)}{E-\Delta_{rK}(B)+i\eta_r}-\frac{w_{rK'}(B)}{E+\Delta_{rK'}(B)+i\eta_r},
\label{eq:A_R}
\end{equation}
with $\mathcal R_{+r}(E,B)=\mathcal R_{-r}(E,-B)$ for time-reversal-related preparations, in which reversing $B$ exchanges both the valley occupations and the transition energies. Here $\Delta_{rK}$ and $\Delta_{rK'}$ are the transition energies in the two valleys and $\eta_r$ is the transition half width. The first term is the transition at $K$ driven by absorbing a $D_-$ quantum. The second is the transition at $K'$ driven by emitting one, which the retarded response requires. Equation~(\ref{eq:A_R}) uses the \mos{} assignment, with $D_-$ selected at $K$. For the \ws{} band-edge contribution, interchange $K$ and $K'$ in Eq.~(\ref{eq:A_R}) and in the occupation-difference bracket of Eq.~(\ref{eq:split_main}). For weak off-resonant shifts in the lossless limit $\eta_r\to0^+$, $E_\pm\simeq E_{\rm ph}+\Pi_\pm(E_{\rm ph},B)$. With transition energies fixed at their zero-field values $\Delta_r$, subtracting the two circular self-energies gives
\begin{equation}
\begin{aligned}
E_+-E_-&\simeq\sum_r|g_r|^2\left(w_{rK'}-w_{rK}\right)\\
&\quad\times\left(\frac{1}{E_{\rm ph}-\Delta_r}+\frac{1}{E_{\rm ph}+\Delta_r}\right),
\end{aligned}
\label{eq:A_split}
\end{equation}
which is Eq.~(\ref{eq:split_main}). The efficiency $\Lambda_r$ changes sign when $\Delta_r$ crosses $E_{\rm ph}$, and its magnitude grows as $1/|\delta_r|$ near resonance. For the \mos{} ensemble of Fig.~\ref{fig:bse}(a), the field-induced shifts of the transition energies give only 0.4\% of $\mu_{\rm eff}$. This two-term response is the standard form for a phonon coupled to electronic transitions~\cite{Thalmeier1977,Chen2026Nonadiabatic}. Adiabatic theories of phonon magnetic moments assume transitions far above the phonon energy, $\Delta_r\gg E_{\rm ph}$~\cite{Ren2021TopologicalMagnetization,Zhang2023GateTunable}, whereas the band-edge pairs here lie below it. This work evaluates first-principles couplings for every mirror-allowed pair among bands 23--34 and compares their transition energies and occupations to identify the dominant pair.

\textit{Appendix B: Band-edge ensemble and Raman readout.}---In Fig.~\ref{fig:bse}(a,b), electrons occupy the four valley-center states of pair 27--28 with a Boltzmann distribution at $12\,{\rm K}$ and total weight $N$. The field shifts the lower level down in one valley and up in the other. The lower-state valley polarization is therefore $\tanh(\beta_{\rm l}\mu_BB/k_BT)$ for any $N$, where $\beta_{\rm l}\mu_B$ is the field slope of the lower level at $K$. Because $\Pi_\alpha$ is linear in the occupations and the phonon residue stays close to unity, the low-field moment scales as $|\mu_{\rm eff}|\simeq2.54\,\mu_BN$. Figure~\ref{fig:bse}(a,b) uses $N=1$, corresponding to one electron per unit cell.
As the valley polarization saturates, the splitting becomes sublinear.
The Raman readout uses excitons of a PBE-based Bethe--Salpeter model~\cite{Onida2002BSE,Marini2009Yambo,Sangalli2019Yambo} (Sec.~S4). The line positions follow the phonon poles, while the optical model sets the readout weights near its own excitonic resonance. The displacement $u$ moves both S layers together along $z$ and Mo oppositely, breaking $\sigma_h$ while preserving threefold rotation. For the finite displacements in Fig.~\ref{fig:bse}(c), $\sigma^+\sigma^-$ and $\sigma^-\sigma^+$ read $D_-$ and $D_+$ with equal weights, and co-circular scattering vanishes. Figure~\ref{fig:bse}(d) isolates the detuning dependence of hybridization in a model retaining pairs 27--28 and 29--30. The calculated couplings and occupation differences, $w_{rK}=w_{rK'}=1/2$, are held fixed while $\Delta_{29,30}=E_{\rm ph}+\delta$ is scanned (Sec.~S3).

\textit{Appendix C: Splitting efficiency and resonant absorption in \ws{}.}---Gating fills the band-edge pocket of \ws{} outward from $K$. For degenerate electrons, the field-induced valley imbalance develops near the Fermi contour. Figure~\ref{fig:ws2}(d) shows $\Lambda({\bf k})$ of pair 27--28 averaged over circles around $K$, along which the detuning varies by less than $0.16\,{\rm meV}$. At $K$, $\Lambda=66.91\,{\rm meV}$, about 36 times the \mos{} value of $1.84\,{\rm meV}$. Shifting $\delta(K)$ by $\pm2\,{\rm meV}$ keeps the ratio between 27 and 59. The larger coupling alone contributes a factor of 9.9, independent of the detuning. The smaller detuning supplies the remaining factor of 3.7, which ranges from 2.7 to 5.9 under the same shifts. For a circular pocket with one occupied branch per valley, the Fermi wave number is $k_F=(2\pi n)^{1/2}$, where $n$ is the total electron density. The field shifts the lower branches of the two valleys by $\pm\varepsilon_Z$, producing a valley density difference $2D\varepsilon_Z$, where $D$ is the density of states per valley. At fixed field in a parabolic band, this density difference is independent of $n$, so the splitting follows $\Lambda$ on the Fermi contour. Equation~(\ref{eq:split_main}) requires the detuning magnitude on the contour to exceed the collective coupling $|g_r|N^{1/2}$. Here $N=nA_{\rm uc}$, with $A_{\rm uc}=8.80\,\text{\AA}^2$ the \ws{} unit-cell area. The solid curve ends at $|\delta|=2\,{\rm meV}$, reached at $n=1.23\times10^{12}\,{\rm cm}^{-2}$ with $|g_r|N^{1/2}=0.58\,{\rm meV}$, and the dashed curve at $|\delta|=1\,{\rm meV}$. The detuning changes sign on a ring of radius $0.036\,\text{\AA}^{-1}$, which the contour reaches at $n=2.08\times10^{12}\,{\rm cm}^{-2}$. Once the occupied pocket reaches this ring, electrons on the ring can absorb the phonon through energy-conserving 27--28 transitions. The 27--28 transitions form a spin-flip continuum about $5\,{\rm meV}$ wide, whereas the collective coupling stays below $1\,{\rm meV}$, so the phonon decays into it and broadens. Discrete hybrid branches, such as those of Fig.~\ref{fig:bse}(d), would require a collective coupling comparable to the continuum width, $N\gtrsim(5\,{\rm meV}/|g_r|)^2\approx0.08$, or $n\sim10^{14}\,{\rm cm}^{-2}$. The same \Epp{} spin-flip channel appears in WSe$_2$ monolayers, in chiral-phonon replicas of dark excitons~\cite{Li2019DarkExcitonPhononReplica,Liu2019ChiralPhononReplicas} and in fast intravalley electron spin relaxation~\cite{Lagarde2024ChiralSpin}.

\end{document}